\documentclass[preprint,12pt,nonatbib]{elsarticle}
\usepackage[a4paper,margin=1in]{geometry}
\usepackage{graphicx}
\graphicspath{{Fig2/}{Fig/}}
\usepackage{amsmath,amssymb,amsthm}
\usepackage{setspace}
\usepackage[numbers,sort&compress]{natbib}
\usepackage{threeparttable}

\theoremstyle{plain}

\newtheorem{proposition}{Proposition}
\newtheorem{corollary}{Corollary}
\theoremstyle{definition}

\theoremstyle{remark}

\usepackage[ruled,vlined,linesnumbered,noend]{algorithm2e}
\SetKwInput{Parameters}{Parameters}
\usepackage{etoolbox}
\AtBeginEnvironment{algorithm}{\singlespacing}
\usepackage[hidelinks]{hyperref}
\begin{document}
\begin{frontmatter}

\title{Decoembedder: Simultaneous QUBO Decomposition and Minor-Embedding for Quantum Annealers}

\author[tec,upv]{Aitor Gómez-Tejedor}
\ead{aitor.gomez-tejedor@tecnalia.com}
\author[qul]{Jose P. Pinilla}
\ead{jpinilla@qulomb.ca}
\author[tec]{Eneko Osaba}
\ead{eneko.osaba@tecnalia.com}
\author[tec]{Esther Villar-Rodriguez}
\ead{esther.villar@tecnalia.com}
\author[upv]{Carlos Gorria-Corres}
\ead{carlos.gorria@ehu.es}

\address[tec]{TECNALIA, Basque Research and Technology Alliance (BRTA), 48160 Derio, Spain}
\address[upv]{University of the Basque Country (UPV/EHU), 48013 Bilbao, Spain}
\address[qul]{Qulomb, Vancouver, Canada}

\begin{abstract}
The limited connectivity of quantum annealers restricts the size of QUBO problems that can be directly embedded into current hardware. We propose \textit{Decoembedder}, a methodology that jointly performs QUBO decomposition and minor-embedding to generate high-quality warm starts for larger instances. Decoembedder combines a variable-selection strategy that promotes the retention of coefficient mass within blocks with an incremental embedding procedure that adapts block sizes to hardware connectivity. We derive upper bounds on the expected optimality gap of the resulting warm starts, distinguishing subproblem solution errors from decomposition errors. We further introduce a \textit{centered} formulation that halves the contribution of cut interactions to the error bound without additional embedding requirements. Experiments on 150 QUBO instances using a D-Wave Advantage2 quantum annealer show that Decoembedder embeds larger subproblems, preserves a greater fraction of the original objective's coefficient mass within them, and produces lower-energy warm starts than a baseline decomposition method. The centered formulation generally improves warm-start quality across both benchmark families and decomposition methods.
\end{abstract}

\end{frontmatter}

\section{Introduction}

The decomposition of combinatorial optimization problems into smaller, more tractable subproblems is a well-established strategy for addressing computationally demanding instances. In the context of quadratic unconstrained binary optimization (QUBO), several methodologies have been proposed to exploit the structure of the original problem and reduce its computational complexity through decomposition and preprocessing techniques \cite{dechter1990enhancement, boros2006preprocessing}.

A QUBO composed of a collection of mutually independent sub-QUBOs can be solved by optimizing each subproblem separately and combining the resulting solutions. However, arbitrary QUBO instances generally do not admit such a decomposition. Partitioning the variables into disjoint subsets necessarily discards the interactions between variables belonging to different subsets when the resulting subproblems are solved independently, potentially distorting the original optimization landscape. This raises the fundamental question of the conditions under which a divide-and-conquer strategy can preserve the essential characteristics of the original problem while remaining computationally advantageous.

In the context of quantum annealing, decomposition acquires particular relevance due to the hardware limitations of existing quantum annealers. The finite number of available qubits and the limited connectivity of their underlying hardware topologies constrain both the size and the interaction structure of the QUBO instances that can be minor-embedded onto a given device. Decomposing larger instances into smaller subproblems provides a means of overcoming these limitations. However, addressing decomposition and minor-embedding as separate tasks may lead to an underutilization of the available hardware resources, particularly when subproblems are constructed according to a predetermined size that does not account for their actual connectivity. Integrating both processes allows the hardware topology and the structure of the problem graph to jointly determine the size and composition of the resulting subproblems.

\subsection{Related Work}
The decomposition of large optimization problems for quantum annealing has been extensively explored in the literature. Early contributions include the decomposition strategies for Ising models investigated by Bian et al. \cite{bian2014discrete} and the hybrid solver \texttt{qbsolv} introduced by Booth et al. \cite{booth2017partitioning}, which iteratively refines a global solution by optimizing smaller subsets of variables. A comparative study by Bass et al. \cite{bass2021optimizing} further highlighted the influence of problem structure, embedding overhead and information exchange between subproblems on the performance of these approaches.

Several criteria have been proposed for selecting the variables to be included in each subproblem. D-Wave's Energy Impact decomposer \cite{dwave_decomposing_2026} (EI) prioritizes variables according to the energy variation associated with individually flipping their values in the current solution, optionally incorporating graph traversal strategies. Alternatively, Atobe et al. \cite{atobe2022hybrid} employ the variability of variable assignments across previously obtained low-energy solutions, while Zhang et al. \cite{zhang2026quantum} consider the magnitude of the QUBO coefficients and the connectivity between variables, progressively reducing the subproblem size when embedding fails.

The integration of decomposition and minor-embedding was previously explored by Okada et al. \cite{okada2019improving}, who exploited the connectivity of both the problem graph and the Chimera topology of D-Wave 2000Q quantum annealers to accommodate larger subproblems than those achievable through conventional complete-graph embeddings.

Other approaches have focused on preserving strongly weighted interactions within subproblems. Inoue et al. \cite{inoue2021traffic} employed graph partitioning techniques for this purpose in the context of traffic signal optimization. Similarly, Jo et al. \cite{jo2022divide} proposed a divide-and-conquer strategy based on weighted community detection and established a relationship between the weight of the interactions crossing block boundaries and the range of local energies that must be considered to preserve the possibility of recovering a globally optimal solution.

\subsection{Contributions}
When decomposition is employed to construct a warm start for the original optimization problem by independently solving the resulting subproblems and combining their solutions, the quality of the partition becomes particularly relevant. Indeed, even if every subproblem is solved to optimality, the resulting global assignment may be far from optimal due to the interactions discarded during decomposition. Consequently, increasing the number of variables accommodated within each subproblem does not necessarily translate into better warm-start solutions, particularly when strongly interacting variables are assigned to different blocks. This observation raises two fundamental questions. How can blocks be constructed so that their associated subproblems are embeddable and retain as much of the original objective as possible while minimizing the weight of the interactions crossing block boundaries? Furthermore, to what extent can the influence of these interactions be preserved without introducing additional embedding requirements?

To address the first question, we propose \textit{Decoembedder} (DE), a methodology for jointly decomposing QUBO instances and minor-embedding the resulting subproblems onto a given hardware topology. Building upon existing embedding techniques available in D-Wave's Ocean SDK\footnote{\url{https://docs.dwavequantum.com/en/latest/ocean/index.html}}, the proposed method progressively enlarges each block as long as a feasible embedding of the corresponding subproblem can be found. At each iteration, additional variables are selected with the aim of maximizing the sum of the absolute values of the original QUBO coefficients retained within the expanded block. This procedure favors the construction of large groups of strongly interacting variables while adapting their size and connectivity to the embedding capacity of the target hardware. Moreover, the methodology is designed to operate on arbitrary target graphs, extending its applicability beyond specific hardware architectures.

To provide a mathematical foundation for this decomposition criterion, we derive upper bounds on the expected optimality gap of the warm start obtained by combining the independently computed subproblem solutions. These bounds distinguish the contribution of the errors incurred when solving the individual subproblems from that introduced by the decomposition itself. In particular, the analysis relates the latter contribution to the weight of the interactions crossing block boundaries, providing a theoretical justification for the construction of large, well-isolated blocks that retain a substantial fraction of the original objective.

To address the second question, we introduce a \textit{centered formulation} of the subproblems that partially preserves the influence of the interactions crossing block boundaries by incorporating part of their contribution into the linear coefficients of their endpoints. We show that this formulation halves the contribution of these interactions to the theoretical error bound while leaving the interaction graphs of the subproblems unchanged. Consequently, the centered formulation can be applied to an existing decomposition without requiring additional embedding resources.

Finally, we conduct an extensive experimental evaluation of the proposed methodology in comparison with existing approaches. The evaluation encompasses two families of QUBO instances of varying sizes and densities, with and without an explicitly imposed cluster structure. We assess the quality of the resulting decompositions and embeddings, examine the extent to which improvements in these properties translate into lower-energy warm-start solutions, and evaluate the impact of the centered formulation. The experimental results highlight the importance of the underlying interaction structure, with the benefits of the proposed methodology being particularly pronounced when the original problem contains strongly interacting groups of variables that can be accommodated by the target hardware. These findings are consistent with the theoretical analysis and illustrate the relevance of accounting for both the distribution of the QUBO coefficients and the embedding constraints during decomposition.


The remainder of this manuscript is organized as follows. Section \ref{sec:theoretical-background} introduces the definitions and theoretical results underlying the proposed method. Section \ref{sec:method} provides a detailed description of the methodology. Section \ref{sec:results} presents the experimental results, and finally, Section \ref{sec:conclusions} draws the main conclusions of the work.

\section{Theoretical background}\label{sec:theoretical-background}

Decomposing a QUBO into smaller subproblems allows a quantum
annealer to address instances that exceed its embedding
capacity. However, independently solving these subproblems
and combining their solutions may introduce an optimality
gap, even when each subproblem is solved to optimality.
In this section, we derive upper bounds on this gap,
distinguishing the contribution of the subproblem solver
errors from that introduced by the decomposition itself.
These bounds provide theoretical criteria for guiding the
decomposition process and motivate an alternative formulation
that partially preserves the influence of discarded
interactions.

\subsection{Definitions}\label{subsec:qubo-decomposition}
We first formalize the decomposition of a QUBO and introduce
the quantities used to characterize the resulting partition. Let $\mathcal N=\{1,\dots,n\}$ index the binary variables of a QUBO problem with objective
\begin{equation}\label{eq:qubo-objective}
 F(x)=\sum_i h_i x_i+\sum_{i<j}J_{ij}x_i x_j,
 \qquad x\in\{0,1\}^{\mathcal N},\qquad F^\star=\min_x F(x).
\end{equation}
Here $h_i$ and $J_{ij}$ denote the linear biases and pairwise interaction coefficients, respectively, and may have either sign. An additive constant is omitted because it cancels in all energy differences considered below. For convenience, set $J_{ji}=J_{ij}$ and $J_{ii}=0$. When the objective is stored as $x^{\mathsf T}Qx$ with $Q$ symmetric, this convention gives $h_i=Q_{ii}$ and $J_{ij}=2Q_{ij}$ for $i<j$.

A decomposition partitions $\mathcal{N}$ into disjoint selected blocks $S_1,\ldots,S_k$ and a residual block $S_0$ containing all remaining variables. If all variables are selected, $S_0$ is empty. Throughout this work, the term \emph{block} refers to a subset of variables defined by the decomposition, whereas a \emph{cluster} denotes a group of variables exhibiting an underlying interaction structure in the original QUBO. Ideally, the selected blocks capture such clusters whenever they exist and the embedding constraints permit.

Each block $S_a$ is associated with a subproblem, also referred to as a sub-QUBO. Restricting the original objective to the terms supported entirely on $S_a$ gives the induced subproblem objective $f_a$. The sum of the absolute coefficients of these terms defines its internal mass $T_a$,
\begin{align}
 f_a(u)&=\sum_{i\in S_a}h_i u_i+
           \sum_{i<j\,;\ i,j\in S_a}J_{ij}u_i u_j,\label{eq:induced-subqubo}\\
 T_a&=\sum_{i\in S_a}|h_i|+
           \sum_{i<j\,;\ i,j\in S_a}|J_{ij}|.\label{eq:internal-masses}
\end{align}

Each linear bias belongs to exactly one block. A quadratic interaction is retained within a block when both endpoints belong to that block and contributes to the cut otherwise. Therefore, the QUBO objective can be written as
\begin{equation}\label{eq:decomposition-identity}
 F(x)=\sum_{a=0}^k f_a(x_{S_a})+C(x),\quad
 C(x)=\sum_{\{i,j\}\in\mathcal E_{\rm cut}}J_{ij}x_ix_j,\quad
 W=\sum_{\{i,j\}\in\mathcal E_{\rm cut}}|J_{ij}|,
\end{equation}
 where $\mathcal E_{\rm cut}$ is the set of unordered interacting pairs with endpoints in distinct blocks.

Here $C(x)$ is the energy contributed by the cut at
assignment $x$, whereas $W$ measures the total
absolute weight of those interactions independently
of any assignment. To describe how strongly a
particular block is coupled to its exterior, define
its boundary weight $B_a$, volume $V_a$, and
conductance $\varphi_a$ by
\begin{equation}\label{eq:volume-conductance}
 B_a=\sum_{i\in S_a,\ j\notin S_a}|J_{ij}|,\qquad
 V_a=T_a+B_a,\qquad \varphi_a=B_a/V_a
\end{equation}
for $V_a>0$, with $\varphi_a=0$ when $V_a=0$. Note that we use the term \emph{conductance} for a one-sided adaptation of graph conductance to QUBO coefficients. In the usual graph-theoretic convention, the volume of a vertex set is defined as the sum of the degrees of its vertices, so that each internal edge is counted twice \cite{andersen2006local}. In the present formulation, each internal interaction is counted only once, and the absolute values of the linear biases are also included. This convention ensures that every coefficient involving at least one variable of the block contributes exactly once to its volume. Consequently, for $V_a>0$, $\varphi_a$ represents the fraction of this coefficient mass associated with interactions crossing the boundary of the block, while $1-\varphi_a$ represents the fraction retained within the induced sub-QUBO. This interpretation is particularly convenient for the construction of subproblems, as our objective is to retain a substantial portion of the original QUBO within each block while limiting the influence of interactions with exterior variables.

The total coefficient mass $T$ counts each coefficient once, whereas each cut edge contributes to the boundaries of both incident blocks. Hence
\begin{equation}\label{eq:global-coefficient-mass}
 T=\sum_i|h_i|+\sum_{i<j}|J_{ij}|=\sum_{a=0}^kT_a+W,
 \qquad \sum_{a=0}^k B_a=2W,\qquad \sum_{a=0}^k V_a=T+W .
\end{equation}
The distinction between $T_a$ and $V_a$ matters when measuring coverage. A boundary interaction contributes to the volume of each of its incident blocks, although neither induced objective contains that interaction. Summing $T_a$ over the selected blocks therefore gives the weight actually retained in their induced sub-QUBOs.

For each selected block $S_a$, let $X_a$ denote a possibly
approximate solution to the corresponding sub-QUBO, and let
$X_0$ denote an arbitrary assignment to the residual variables.
The concatenation $X=(X_0,X_1,\ldots,X_k)$ constitutes a
warm start for the original QUBO.

The additive optimality gap of each subproblem solution or block assignment is
defined as
\begin{equation}
    e_a(X_a)=f_a(X_a)-\min_v f_a(v).
\end{equation}
Allowing the subproblem solutions to be random, let
$\varepsilon_a$ be an upper bound on
$\mathbb E[e_a(X_a)]$. All expectations are taken for a
fixed instance and partition. The subproblem solutions
may be statistically dependent.

The following analysis separates these contributions and identifies which properties of a partition can be assessed before the subproblems are solved.

\subsection{Energy bounds for the warm start}\label{subsec:energy-guarantees}
The first bound compares the concatenated assignment with a global minimizer of the original QUBO. Both assignments are evaluated on the full objective, so their energy difference includes the interactions omitted from the block solves. 

A related bound arises in maximum a posteriori inference for pairwise Markov random fields. Jung and Shah \cite[Lemma~5]{jung2007local} and Blondel et al.\ \cite[Lemma~3]{blondel2021partition} bound the loss from solving disconnected components exactly by the sum of the ranges of the omitted pairwise log-potentials. Taking $-F$ as the log-score gives a range of $|J_{ij}|$ for each omitted interaction. We retain this argument and account explicitly for the expected additive error of each block solver.

\begin{proposition}\label{thm:result-1}
Let $X$ be the concatenation of the assignments $X_a$ for all blocks, including the residual block. If $\mathbb E[e_a(X_a)]\le\varepsilon_a$ for every $a$, then
\begin{equation}\label{eq:result-1}
 \mathbb E[F(X)-F^\star]\le\sum_{a=0}^k\varepsilon_a+W .
\end{equation}
\end{proposition}
\begin{proof}
Let $x^\star$ minimize $F$. Since $f_a(x^\star_{S_a})\ge\min f_a$, the contribution $f_a(X_a)-f_a(x^\star_{S_a})$ is at most $e_a(X_a)$. Each binary product takes values in $\{0,1\}$, so each cut interaction contributes at most $|J_{ij}|$ to $C(X)-C(x^\star)$. Summing these bounds in \eqref{eq:decomposition-identity} and taking expectations gives \eqref{eq:result-1}.
\end{proof}

In the induced formulation, interactions crossing the boundaries of the partition are entirely discarded from the block objectives. Nevertheless, part of their influence can be retained without introducing additional couplings into the sub-QUBOs by least-squares approximating each quadratic interaction with linear terms, following the principles of pseudo-Boolean function approximation \cite{hammer1992approximations}. In particular, expanding each cut interaction about the midpoint of the binary domain yields the identity
\begin{equation}\label{eq:centered-edge-identity}
 J_{ij}x_ix_j=\tfrac12J_{ij}(x_i+x_j)
 +J_{ij}(x_i-\tfrac12)(x_j-\tfrac12)-\tfrac14J_{ij}.
\end{equation}

The linear component of this expansion can be incorporated into the two incident blocks by adding half of the signed interaction coefficient to the linear bias of each endpoint. The second term remains a quadratic interaction between variables belonging to different blocks and must therefore be discarded to preserve their independence. However, the range of values it can attain is narrower than that of the original quadratic interaction, thereby reducing its contribution to the optimality gap bound, as shown in the proof of Proposition~\ref{thm:result-4}. Finally, the constant term cancels when comparing the objective values of any two assignments. Applying this allocation to every cut edge defines the centered block objective
\begin{equation}\label{eq:centered-block-objective}
 \widetilde f_a(u)=f_a(u)+\tfrac12\sum_{i\in S_a,\ j\notin S_a}J_{ij}u_i .
\end{equation}

An alternative interpretation of the centered
decomposition follows from the equivalence between
the QUBO and Ising formulations \cite{lucas2014ising}. Under the standard
change of variables $\sigma_i=2x_i-1$, each quadratic
interaction can be expressed as
\begin{equation}
 J_{ij}x_ix_j =
 \frac{J_{ij}}{4}
 \left(1+\sigma_i+\sigma_j+\sigma_i\sigma_j\right).
\end{equation}
Consequently, transforming the original QUBO into
its Ising representation automatically incorporates
part of each interaction into the local fields of
its endpoints. Removing the inter-block couplings
while preserving these fields therefore yields,
up to an additive constant, the centered block
objectives defined in
\eqref{eq:centered-block-objective}.

For an assignment $\widetilde X_a$ returned by the corresponding block solver, we define its optimality gap as $\widetilde e_a(\widetilde X_a)=\widetilde f_a(\widetilde X_a)-\min\widetilde f_a$. The following proposition establishes how this reformulation reduces the contribution of cut interactions to the expected optimality gap bound.

\begin{proposition}\label{thm:result-4}
If $\mathbb E[\widetilde e_a(\widetilde X_a)]\le\widetilde\varepsilon_a$ for $a=0,\ldots,k$, then the concatenated assignment $\widetilde X$ satisfies
\begin{equation}\label{eq:result-4}
 \mathbb E[F(\widetilde X)-F^\star]\le\sum_{a=0}^k\widetilde\varepsilon_a+W/2 .
\end{equation}
\end{proposition}
\begin{proof}
Summing \eqref{eq:centered-edge-identity} over all cut edges expresses $F$ as the sum of the centered block objectives, the remaining centered interactions, and an additive constant. Since $x_i,x_j\in\{0,1\}$, each product $(x_i-\tfrac12)(x_j-\tfrac12)$ takes values in $\{-\tfrac14,\tfrac14\}$. Hence, the contribution of each remaining interaction differs by at most $|J_{ij}|/2$ between any two assignments. Summing these contributions over all cut edges yields an upper bound of $W/2$. As the additive constant cancels when comparing assignments, the result follows by applying the argument of Proposition~\ref{thm:result-1} to the centered block objectives.
\end{proof}
The preceding result raises the question of whether an alternative modification of the linear biases could further reduce the contribution of the cut interactions to the optimality gap bound. \ref{app:simmetric_cut_optimality} shows that, among all possible approximations of the cut function $C$ by linear terms and an additive constant, the centered allocation minimizes the maximum difference in the discarded contribution between any two assignments. This optimality property holds even when the linear biases are determined jointly from all cut interactions. Nevertheless, modifying the linear biases also changes the block objectives and may affect the errors incurred by their solvers. Consequently, this optimality property does not necessarily translate into a lower warm-start energy at a fixed computational budget.

\paragraph{An unsolved residual block}
In the intended application, the annealer solves only the subproblems associated with the selected blocks $S_1,\ldots,S_k$. The residual variables still require values to complete the warm start, but these may be assigned without solving the corresponding residual subproblem. For any such choice, the gap on $f_0$ is at most $T_0$, since the value of each binary monomial changes by at most one between assignments. The linear terms introduced by centering contribute at most a further $B_0/2$ to the range of $\widetilde f_0$. Substituting these estimates for the residual errors in \eqref{eq:result-1} and \eqref{eq:result-4} gives
\begin{align}
 \mathbb E[F(X)-F^\star]&\le\sum_{a=1}^k\varepsilon_a+T_0+W,\label{eq:result-1_2}\\
 \mathbb E[F(\widetilde X)-F^\star]&\le\sum_{a=1}^k\widetilde\varepsilon_a+T_0+(W+B_0)/2.\label{eq:result-4_2}
\end{align}
Let $W_{\rm ss}$ be the total absolute weight of cut edges joining two selected blocks. Every other cut edge meets the residual block, so $W=W_{\rm ss}+B_0$. Centering thus reduces the structural penalty in \eqref{eq:result-4_2} by exactly $W_{\rm ss}/2$ relative to \eqref{eq:result-1_2}. The two penalties coincide when every cut edge meets the residual block. When the residual block is empty, centering reduces the penalty from $W$ to $W/2$.

\subsection{Block stability under restored interactions}\label{subsec:conditional-stability}
The preceding bounds describe the energy of a complete assignment. A complementary question arises at the level of an individual block. Once the exterior variables have been assigned, how much could the energy improve by revising the assignment within that block? For a fixed exterior configuration $y$, this improvement is the conditional regret of the assignment $u$ on $S$,
\begin{equation}\label{eq:conditional-regret}
 r_S(u;y)=F(u,y)-\min_v F(v,y).
\end{equation}
\begin{proposition}\label{thm:result-5}
For any block assignment $u$ and exterior configuration $y$, the induced and centered objectives on $S$ give the respective bounds
\begin{equation}\label{eq:pointwise-conditional-regret}
 r_S(u;y)\le e_S(u)+B_S,\qquad
 r_S(u;y)\le\widetilde e_S(u)+B_S/2 .
\end{equation}
\end{proposition}
\begin{proof}
For fixed $y$, the terms of $F(u,y)$ that depend on $u$ sum to $f_S(u)+\sum_{i\in S,j\notin S}J_{ij}u_i y_j$. Comparing $u$ with a conditional minimizer bounds the difference in the first term by $e_S(u)$ and that in the second by $B_S$. The same sum can be written as $\widetilde f_S(u)+\sum_{i\in S,j\notin S}J_{ij}u_i(y_j-1/2)$. Since $|y_j-1/2|=1/2$, the boundary term now varies by at most $B_S/2$.
\end{proof}
Because these inequalities hold for every exterior configuration, they also bound the expected worst-case regret $\mathbb E[\max_y r_S(U;y)]$ when the solver returns a random assignment $U$. Dividing by $V_S>0$ expresses the boundary contribution per unit of block volume as $\varphi_S$ for the
induced formulation and $\varphi_S/2$ for the centered formulation. This provides a local energy interpretation of conductance even before the remaining blocks have been constructed.

\ref{subsec:hamming-stability} extends this analysis to assignment stability by establishing conditions under which the subproblem solver error and boundary interactions bound
the expected Hamming distance to a global minimizer. It also examines the agreement between the resulting warm starts and independently obtained reference solutions.

\subsection{Normalized optimality gap and retained coefficient mass}
\label{subsec:normalized}

To facilitate comparisons across instances with different
coefficient scales, we normalize the optimality gap by the total
coefficient mass $T$. For $T>0$, define
\begin{equation}\label{eq:fractions}
    \Delta_T(x)=\frac{F(x)-F^\star}{T},
    \qquad
    s=\frac{\sum_{a=1}^k T_a}{T},
\end{equation}
where $s$ denotes the fraction of the original coefficient mass
retained within the selected blocks. Since $T$ bounds the
range of $F$, we have $0\le\Delta_T(x)\le 1$. Moreover, this
normalization is invariant under additive shifts and positive
rescalings of the objective.

\begin{corollary}\label{cor:normalized}
Under the error guarantees for the selected subproblems of
\eqref{eq:result-1_2} and \eqref{eq:result-4_2}, the following
bounds hold for any initialization of the residual block:
\begin{align}
 \mathbb E[\Delta_T(X)]
 &\le \frac{\sum_{a=1}^k\varepsilon_a}{T}
 +1-s,\label{eq:norm-induced}\\
 \mathbb E[\Delta_T(\widetilde X)]
 &\le \frac{\sum_{a=1}^k\widetilde\varepsilon_a}{T}
 +1-s-\frac{W_{\rm ss}}{2T}.
 \label{eq:norm-centered}
\end{align}
\end{corollary}

\begin{proof}
The result follows by substituting $T_0+W=T(1-s)$ and
$W=B_0+W_{\rm ss}$ into \eqref{eq:result-1_2} and
\eqref{eq:result-4_2}, and dividing by $T$.
\end{proof}

In both formulations, the first term represents the aggregate
solver error bound relative to the total coefficient mass,
while the remaining terms quantify the structural penalty
introduced by the decomposition. The retained fraction $s$
is computed from the original coefficients in both cases,
allowing direct comparison of the two formulations.

In particular, suppose that the expected solver error for
each induced subproblem satisfies
$\mathbb E[e_a(X_a)]\le\rho T_a$ for some common
$0\le\rho<1$. Then \eqref{eq:norm-induced} yields
\begin{equation}\label{eq:retained-error}
    \mathbb E[\Delta_T(X)]\le 1-(1-\rho)s.
\end{equation}
Thus, for a fixed solver error rate $\rho$, the upper bound
decreases linearly with the retained coefficient mass.
The more accurately the subproblems are solved, the greater
the benefit of retaining a larger fraction of the original
objective.

\subsection{Implications for block construction}
For a given partition, the structural contribution to the warm-start bound can be evaluated directly from the coefficient mass retained within the selected blocks and the weight of the cut. These quantities become available only after the partition has been specified. Decoembedder, however, constructs the selected blocks sequentially. Starting from the original QUBO, the method selects a block whose associated subproblem is embeddable, sets its variables aside, and considers the remaining variables when constructing the next block. A variable outside the current candidate may therefore belong to a subsequent block or remain in the residual block. At the time of selection, the final values of $W$ and $B_0$ are generally unknown.

A candidate block can nevertheless be assessed from the coefficients already available. Its internal mass $T_S$ measures how much of the objective would be retained by solving it, while its boundary weight $B_S$ measures the strength of the interactions through which exterior variables can influence its solution. Conductance relates these two quantities. For candidates with the same positive internal mass, the identity $B_S=T_S\varphi_S/(1-\varphi_S)$ shows that the candidate with lower conductance has the smaller boundary penalty in Proposition~\ref{thm:result-5}. When the internal masses differ, both quantities matter: a small, isolated block may have low conductance while accounting for little of the original objective.

The connection with the completed partition follows by counting the two endpoints of each cut edge, which gives $2W=\sum_{a=1}^k V_a\varphi_a+B_0$, with $B_0=V_0\varphi_0$. Thus each selected block contributes its volume-weighted conductance to the boundary sum. The residual contribution also depends on which exterior variables remain unselected at termination. This accounting uses boundaries in the original graph, including edges to previously selected blocks. A score evaluated on the remaining graph measures only connections still present at that extraction step.

These observations motivate the construction described in the following section. Among candidates that can be embedded and solved within the available budget, the aim is to retain substantial internal mass while favoring lower conductance at comparable coverage. Since later choices also affect the completed partition, the experiments examine the fractions of the total coefficient mass retained within the selected blocks, discarded through cut interactions, and associated with the residual block. Evaluating the resulting warm starts on the original objective then tests whether these structural properties are associated with improved initial energies.
\section{Method}\label{sec:method}

The proposed method progressively enlarges a block of variables
while maintaining a feasible minor embedding of its associated
subproblem. At each iteration, a batch of additional variables
is selected, and the algorithm attempts to extend the current
embedding accordingly. Variable selection is guided by a
priority queue designed to favor blocks with substantial
internal coefficient mass and low conductance. The procedure
is presented in Algorithm~\ref{alg:decoembedder}.

Let $G=(\mathcal{N},\mathcal{E})$ denote the interaction
graph of the QUBO defined in~\eqref{eq:qubo-objective},
where $\{i,j\}\in\mathcal{E}$ if and only if $J_{ij}\neq 0$.
Let $R\subseteq\mathcal{N}$ denote the set of variables
remaining at the current decomposition step, with
$R=\mathcal{N}$ initially, and let $N_R(i)$ denote the
neighborhood of variable $i$ in the induced graph $G[R]$.

The initial variable, or seed, is selected as the variable
with the largest sum of its absolute linear bias and the
absolute weights of its incident interactions in the
remaining graph (line~\ref{line:seed}), i.e.,
\begin{equation}\label{eq:seed-selection}
    i^\star \in \arg\max_{i\in R}
    \left(
    |h_i| + \sum_{j\in N_R(i)} |J_{ij}|
    \right).
\end{equation}

The priority queue is then initialized with the neighbors
of the seed (lines~\ref{line:init-block}%
--\ref{line:init-queue}). Given a current block $S\subseteq R$,
the priority of each candidate variable $i\in R\setminus S$
is defined as
\begin{equation}\label{eq:variable-priority}
    P_S(i)
    = |h_i| + \sum_{j\in S}|J_{ij}|
    = T_{S\cup\{i\}}-T_S.
\end{equation}
By~\eqref{eq:internal-masses}, this priority corresponds
exactly to the increase in internal coefficient mass
obtained by adding variable $i$ to $S$.

At each selection step, the variable with the highest
priority is removed from the queue and added to the block.
Its previously undiscovered neighbors in $G[R]$ are inserted
into the queue, and the priorities of its neighbors already
present in the queue are increased by the absolute weights
of the corresponding interactions. This procedure is
implemented by $\mathrm{GetNextVariables}$
(lines~\ref{line:initial-selection}
and~\ref{line:batch-selection}).

\begin{figure}[h!]
    \centering
    \includegraphics[width=\linewidth]{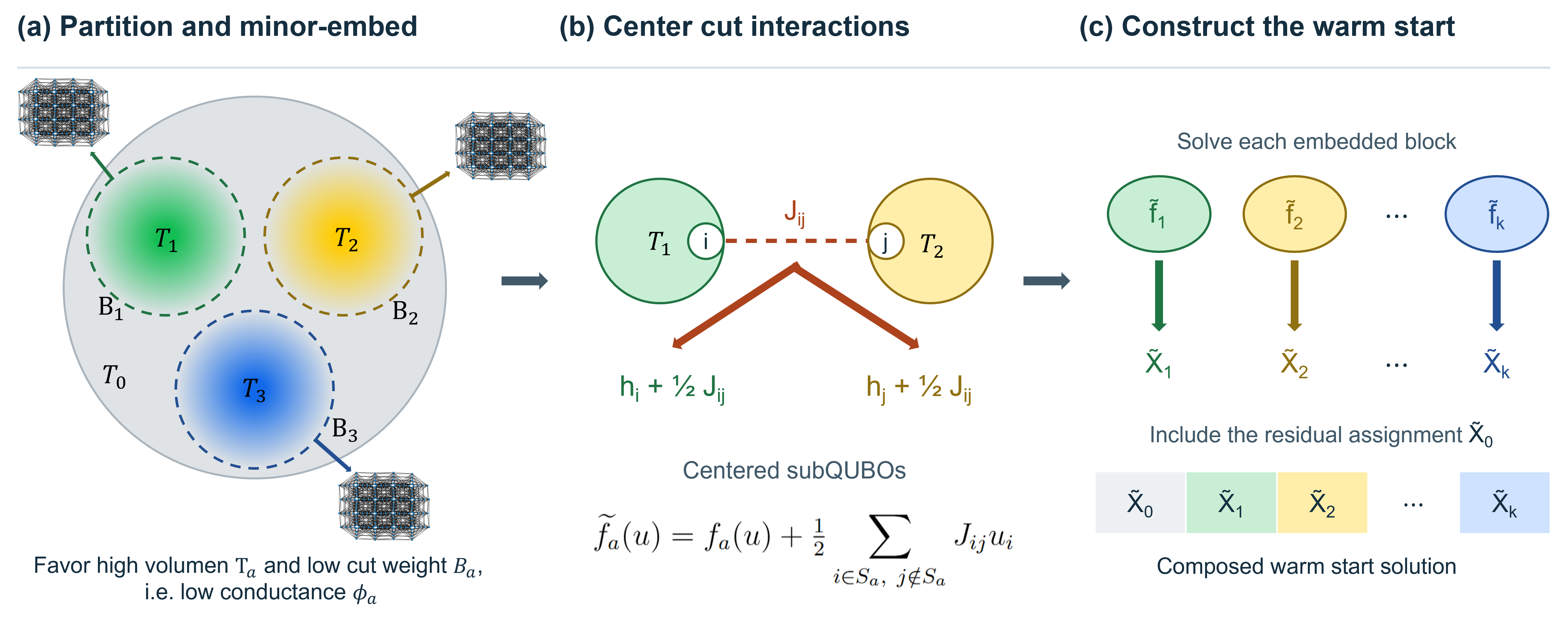}
    \caption{Construction of a warm start with Decoembedder.
    (a) Blocks $S_1,\ldots,S_k$ are grown sequentially subject
    to hardware embedding constraints, favoring large internal
    coefficient mass $T_a$ and low conductance $\varphi_a$.
    The gray region $S_0$ contains the remaining variables.
    Dashed lines represent interactions between blocks.
    Their total absolute weight $W$ determines the cut
    contribution to the warm-start bound.
    (b) Each cut interaction contributes half its signed
    coefficient $J_{ij}$ to the linear bias of each endpoint,
    preserving part of its influence in the two block objectives.
    (c) The solutions of the centered subproblems are combined
    with an assignment to $S_0$ to initialize optimization of
    the full QUBO. When all variables belong to selected blocks,
    centering reduces the cut penalty from $W$ to $W/2$.}
    \label{fig:scheme}
\end{figure}

This selection strategy greedily maximizes the increase
in internal coefficient mass at each step among the
variables in the priority queue. By favoring variables
with strong interactions with the current block, it also
encourages the construction of blocks with low conductance
and may help preserve underlying clusters whenever they exist.

The initial block size is determined by the largest clique
embedding obtained using D-Wave's polynomial-time Clique
Embedding (CE) routine
\mbox{\texttt{get\_largest\_clique\_embedding}}~\cite{boothby2016fast}
(line~\ref{line:clique-size}).
The resulting clique capacity $c$ depends on the working
graph of the target hardware. For instance, clique embeddings
of 174 and 101 logical variables have been obtained on
D-Wave's \texttt{Advantage\_system6.1}~\cite{gomez2026addressing}
and \texttt{Advantage2\_system1}~\cite{jeong2026embedding},
respectively.

If the QUBO contains at most $c$ variables, the entire
problem is embedded directly
(lines~\ref{line:direct-embedding}%
--\ref{line:direct-return}). Otherwise, the initial block
is constructed by selecting up to $c$ variables according
to the priority-queue strategy and assigning them to the
clique embedding
(lines~\ref{line:initial-selection}%
--\ref{line:clique-embedding}).

D-Wave's Minorminer (MM)~\cite{cai2014practicalheuristicfindinggraph}
is then used to enlarge the block and extend the corresponding
embedding iteratively. At each iteration, up to $m$ additional
variables are selected, where $m$ is a tunable parameter
with a default value of 10 (line~\ref{line:batch-selection}).
MM subsequently attempts to embed the enlarged subproblem
(line~\ref{line:mm-embedding}). The embedding from the
previous iteration initializes the chains of the existing
variables, allowing MM to reuse or refine them as needed.
The newly added variables start with empty chains, following
MM's default initialization.

Reusing the previous embedding motivates a short time budget
for each extension attempt. The parameter
$\tau_{\mathrm{intra}}$ (\texttt{intra\_timeout}) specifies
the wall-clock time limit for each MM call and defaults
to 10~ms.

Whenever an extension succeeds, both the selected block
and its embedding are updated (line~\ref{line:update}).
The procedure terminates when the priority queue is empty
or MM fails to find a valid embedding of the enlarged
subproblem within the prescribed time limit
(line~\ref{line:break}). The last successfully constructed
block and its corresponding minor embedding are then
returned (line~\ref{line:return}).

In Algorithm~\ref{alg:decoembedder}, $H$ denotes the target
hardware graph and $\mathcal{Q}$ the priority queue.
For a block $S\subseteq R$, $\phi$ denotes a minor embedding
of the induced interaction graph $G[S]$ into $H$.
The symbols $S'$ and $\phi'$ denote the tentative enlarged
block and its corresponding candidate embedding, respectively.
The procedure $\mathrm{GetNextVariables}$ updates
$\mathcal{Q}$ in place according to
\eqref{eq:variable-priority}.

\begin{algorithm}[h!]
    \SetAlgoLined
    \LinesNumbered
    \small

    \KwIn{QUBO objective $F$, remaining variable set
    $R\subseteq\mathcal{N}$, target hardware graph $H$}

    \Parameters{Batch size $m$ and timeout
    $\tau_{\mathrm{intra}}$}

    \KwOut{Selected block $S$ and corresponding minor
    embedding $\phi$}

    $c \leftarrow \mathrm{CE.MaxCliqueSize}(H)$
    \nllabel{line:clique-size}\;

    \If{$|R| \leq c$}{
        $\phi \leftarrow
        \mathrm{CE.FindEmbedding}(R,H)$
        \nllabel{line:direct-embedding}\;

        \Return{$R,\phi$}
        \nllabel{line:direct-return}\;
    }

    $i^\star \leftarrow
    \displaystyle\arg\max_{i\in R}
    \left(
    |h_i|+\sum_{j\in N_R(i)}|J_{ij}|
    \right)$
    \nllabel{line:seed}\;

    $S \leftarrow \{i^\star\}$
    \nllabel{line:init-block}\;

    $\mathcal{Q} \leftarrow
    \mathrm{PriorityQueue}(N_R(i^\star),P_S)$
    \nllabel{line:init-queue}\;

    $S \leftarrow
    \mathrm{GetNextVariables}(S,\mathcal{Q},c-1)$
    \nllabel{line:initial-selection}\;

    $\phi \leftarrow
    \mathrm{CE.FindEmbedding}(S,H)$
    \nllabel{line:clique-embedding}\;

    \While{$\mathcal{Q} \neq \emptyset$}{
        $S' \leftarrow
        \mathrm{GetNextVariables}(S,\mathcal{Q},m)$
        \nllabel{line:batch-selection}\;

        $\phi' \leftarrow
        \mathrm{MM.FindEmbedding}
        (G[S'],H,\phi,\tau_{\mathrm{intra}})$
        \nllabel{line:mm-embedding}\;

        \If{$\phi' = \emptyset$}{
            \textbf{break}
            \nllabel{line:break}\;
        }

        $(S,\phi) \leftarrow (S',\phi')$
        \nllabel{line:update}\;
    }

    \Return{$S,\phi$}
    \nllabel{line:return}\;

    \caption{Decoembedder}
    \label{alg:decoembedder}
\end{algorithm}

To construct a partition of the original QUBO,
Decoembedder repeatedly applies
Algorithm~\ref{alg:decoembedder}, starting with
$R=\mathcal{N}$, as illustrated in Figure~\ref{fig:scheme}.
At each decomposition step $a$, the algorithm returns a
selected block $S_a$ and its corresponding minor embedding
$\phi_a$, after which the remaining variable set is updated
as $R\leftarrow R\setminus S_a$. The process terminates
once a prescribed number of blocks has been constructed
or all variables have been selected. The remaining variables
form the residual block $S_0=R$.

As the decomposition progresses, the remaining variables
may account for a smaller share of the original coefficient
mass. Subproblems associated with blocks constructed at
later stages may therefore contribute less to the quality
of the combined assignment.

The resulting partition and minor embeddings allow the
subproblems associated with $S_1,\ldots,S_k$ to be solved
independently on the quantum annealer under either the
induced formulation $f_a$ or the centered formulation
$\widetilde f_a$. Combining their solutions with an
assignment to $S_0$ yields a complete assignment whose
quality depends on both the accuracy of the subproblem
solutions and the interactions crossing block boundaries.
In a hybrid optimization workflow, this assignment serves
as a warm start for a subsequent solver that can refine
it with respect to the full QUBO objective.

\section{Results}\label{sec:results}

By jointly addressing the decomposition and minor-embedding of QUBO instances, Decoembedder aims to increase both the number of variables and the fraction of the original objective that can be optimized on the quantum processing unit (QPU), while minimizing the weight of the interactions discarded during decomposition. As suggested by the theoretical analysis in Section~\ref{sec:theoretical-background}, preserving a larger fraction of the original objective within the individual subproblems is expected to improve the quality of the warm-start solutions obtained by combining their independently computed solutions.

In this section, we experimentally investigate the extent to which these theoretical considerations translate into practical improvements in performance. To this end, we consider two families of QUBO instances, with and without an explicitly imposed cluster structure, allowing us to assess the effectiveness of the proposed methodology under different structural conditions.

The experimental evaluation comprises two complementary perspectives. First, we assess the quality of the decompositions and their corresponding minor embeddings prior to solving the subproblems, examining the distribution of the original coefficient mass and the utilization of the available hardware resources. Second, we evaluate the quality of the resulting warm-start solutions in terms of their energy under the original QUBO objective. In addition, we investigate whether the theoretical improvement in the error bound provided by the centered formulation introduced in Section~\ref{sec:theoretical-background} translates into empirical improvements in solution quality across the different decomposition strategies.

Finally, DE is evaluated under different computational time budgets for the iterative extension of the embeddings, enabling an analysis of the trade-off between computational cost and solution quality. Throughout the experiments, three traversal strategies of D-Wave's Energy Impact decomposer, combined with clique embedding, are employed as baselines.

\subsection{Experimental setup}

\paragraph{Benchmark instances}
The experimental evaluation considers two families of randomly generated QUBO instances with different interaction structures. These families were selected to investigate the performance of the decomposition methods both in the presence and absence of an explicitly imposed cluster structure, and to assess how these structural differences affect the ability of each method to retain the original objective within the resulting subproblems. The two families are described below:

\begin{itemize}
    \item{Erd\H{o}s--R\'enyi (ER).} The interaction graph of each instance is generated according to the Erd\H{o}s--R\'enyi random graph model~\cite{erdds1959random}, in which each pair of the $n$ variables is independently connected with probability $p$. The linear coefficients $h_i$ and the quadratic coefficients $J_{ij}$ associated with the generated interactions are independently sampled from a uniform distribution over $[-1,1]$. No underlying cluster structure is imposed during generation.

    \item{Synthetically Clustered (SC).} Each instance is initially constructed by generating $k$ disjoint Erd\H{o}s--R\'enyi graphs~\cite{erdds1959random} of $c$ variables each, with an intra-cluster connection probability $p$. Subsequently, $kc/2$ additional variables are introduced following the Barab\'asi--Albert preferential attachment mechanism~\cite{barabasi1999emergence}, whereby each new variable is connected to ten existing variables with probabilities proportional to their degrees. The resulting interaction graph contains $n=3kc/2$ variables. The linear coefficients $h_i$ are independently sampled from a uniform distribution over $[-1,1]$. To determine the quadratic coefficients, a two-dimensional spring layout of the resulting interaction graph is computed using the NetworkX~\cite{hagberg2008exploring} implementation of the Fruchterman--Reingold model~\cite{fruchterman1991graph}. Each interaction is assigned a magnitude equal to the reciprocal of the Euclidean distance between its endpoints in this layout and an independently sampled random sign, such that
    \[
    J_{ij}=\frac{\sigma_{ij}}
    {\|\mathbf{r}_i-\mathbf{r}_j\|_2},
    \qquad \sigma_{ij}\sim\mathcal{U}(\{-1,+1\}),
    \]
    where $\mathbf{r}_i\in\mathbb{R}^2$ denotes the position of variable $i$ in the resulting layout. This construction favors stronger interactions between nearby variables, reinforcing the weighted cluster structure of the generated instances.
\end{itemize}

Table~\ref{table:setup} summarizes the parameter configurations
considered for each benchmark family. In total, 150 independent
QUBO instances were generated across 30 parameter combinations.

\begin{table*}[htbp]
\centering
\small
\renewcommand{\arraystretch}{1.3}
\setlength{\tabcolsep}{3.5pt}
\caption{Benchmark families and experimental parameter
configurations. For SC instances, the total number of
variables is given by $n=3kc/2$. The connection probability
$p$ applies to all pairs of variables in ER instances and
to pairs of variables within each planted cluster in SC
instances.}
\label{table:setup}
\begin{tabular}{lcccccc}
\hline
Family &
\shortstack{Problem size\\$n$} &
\shortstack{Number of\\clusters $k$} &
\shortstack{Cluster\\size $c$} &
\shortstack{Connection\\probability $p$} &
\shortstack{Instances per\\combination} &
\shortstack{Total\\instances}\\
\hline
ER & $250,500,1000,5000$ & --- & --- &
$0.1,0.5,0.75$ 
& 5 & 60\\
SC & $150$--$1500$ & $1,3,5$ &
$100,150,200$ & $0.1,0.5$ 
& 5 & 90\\
\hline
\end{tabular}
\end{table*}

\paragraph{Quantum hardware}
We conducted all quantum annealing experiments on D-Wave's
\texttt{Advantage2 System~1}, which implements the Zephyr $Z_{12}$
topology~\cite{dwave_qpu_properties}. The target graph used
throughout the experiments corresponded to the device's
working graph, obtained by excluding unavailable qubits and
couplers from the ideal Zephyr topology~\cite{dwave_topologies}.
At the time of access (December~22, 2026), the working graph
was identified by \mbox{\texttt{graph\_id = 01ad85bde1}}.

The largest clique successfully embedded on this working graph
using D-Wave's Clique Embedding algorithm~\cite{boothby2016fast}
contained 101 logical variables. The resulting embedding was
used for all EI variants and served as the initial embedding
for DE.

\paragraph{Decomposition methods}
We compared our method against three traversal strategies of D-Wave's EI decomposer. EI prioritizes variables according to their \textit{energy impact}, i.e., the energy variation associated with individually flipping their binary values from a given initial configuration. In all experiments, the all-zero configuration was employed for this purpose, such that the energy variation associated with flipping variable $i$ reduces to its linear coefficient $h_i$.

\begin{itemize}
    \item{EI energy.} Variables are selected directly in descending order of energy impact, independently of their connectivity in the interaction graph.

    \item{EI BFS.} Starting from the highest-ranked available variable, the subproblem is constructed through a breadth-first traversal of the interaction graph, prioritizing variables according to their proximity to the initial variable.

    \item{EI PFS.} The subproblem is constructed through a priority-first traversal of the interaction graph. At each iteration, the variable with the highest energy impact among the available neighbors of the current subproblem is selected.
\end{itemize}

All three EI variants used a nominal block size of 101 variables. DE selected the initial 101 variables of each block using a priority queue that ranks candidates according to the increase in the sum of absolute QUBO coefficients retained within the growing block. Consequently, the priority of a candidate increases as variables with which it shares strong interactions are incorporated into the block. This criterion can therefore lead to substantially different variable selections even when DE and EI construct blocks of the same size.

Starting from the clique embedding, DE attempted to extend each block by batches of $m=10$ variables, supplying Minorminer (MM) with the embedding obtained in the previous iteration. We considered three values of
\texttt{intra\_timeout}, namely $0.1$, $1$, and $10$~ms per MM call, and denote the corresponding configurations by $\mathrm{DE}_{0.1}$, $\mathrm{DE}_{1}$, and $\mathrm{DE}_{10}$, respectively. Since the timeout applies to individual extension attempts, the total construction time also depends on the number of attempts performed across all blocks.

All methods constructed mutually disjoint blocks, with an upper limit of five subproblems for ER instances and $k$ subproblems for SC instances. Although the latter limit corresponds to the number of planted clusters, no information regarding cluster membership was provided to any of the decomposition methods.

\paragraph{Sampling and warm-start construction}
For each of the 150 benchmark instances, three trials were conducted, yielding a total of 450 trials. In each trial, all six algorithmic configurations were applied to the same QUBO instance. Each resulting decomposition was evaluated under both the induced and centered formulations introduced in Section~\ref{sec:theoretical-background}, keeping the partition and the corresponding minor embeddings fixed across formulations.

Each selected subproblem was independently sampled on the quantum annealer using 1,000 reads per formulation. The annealing time, chain strength, chain-break resolution and automatic coefficient scaling were determined using D-Wave's default parameter values and procedures. For each subproblem, the lowest-energy sample was selected according to the corresponding objective function. The selected samples were then combined into a complete warm start by assigning zero to all residual variables. The resulting assignment was evaluated on the original QUBO, including all interactions discarded during decomposition.

The combination of six algorithmic configurations and two formulations yielded 12 QPU-based warm starts per trial, resulting in a total of 5,400 warm starts across the experimental design.

\subsection{Warm-start quality and the effect of centering}\label{subsec:de-warm-quality}

We first compare the quality of the assignments obtained by combining the independently sampled subproblem solutions. We then examine whether centering improves these assignments for a given decomposition. In both comparisons, the energy includes all interactions in the original QUBO, including those between different blocks.

We evaluate each warm start immediately after composition, before any subsequent optimization of the full QUBO. For each instance, we obtained a common reference assignment $x^{\mathrm{ref}}$ by running tabu search on the original objective from 20 random initial assignments, with a timeout of 100~ms per start. None of these searches was initialized from a QPU warm start. We retained the lowest-energy assignment returned by this independent search and used its energy $F_{\rm ref}=F(x^{\mathrm{ref}})$ for all trials, methods and formulations on that instance.

With $T=\sum_i |h_i|+\sum_{i<j}|J_{ij}|$, we define the normalized reference gap of a warm start $X$ as
\[
  g(X)=\frac{F(X)-F_{\rm ref}}{T}.
\]
Lower values indicate better warm starts. The reference provides a feasible energy with no guarantee of optimality. A negative gap therefore indicates that the warm start improves on the reference. For a given instance, the reference shifts all gaps by the same amount and cancels in the paired gain from centering,
\[
 G_{\rm warm}=g(X_{\rm ind})-g(X_{\rm cen})
 =\frac{F(X_{\rm ind})-F(X_{\rm cen})}{T}.
\]
We pair assignments within each trial and method, so that both formulations share the same blocks, embeddings and residual values. Positive gains favor centering. We average gaps and paired gains over the three trials of each instance before computing family-level summaries. The median paired gain can therefore differ from the difference between the two median gaps. The numerical summaries reported from the figures are approximate.

\begin{figure*}[htbp]
\centering
\includegraphics[width=\linewidth]{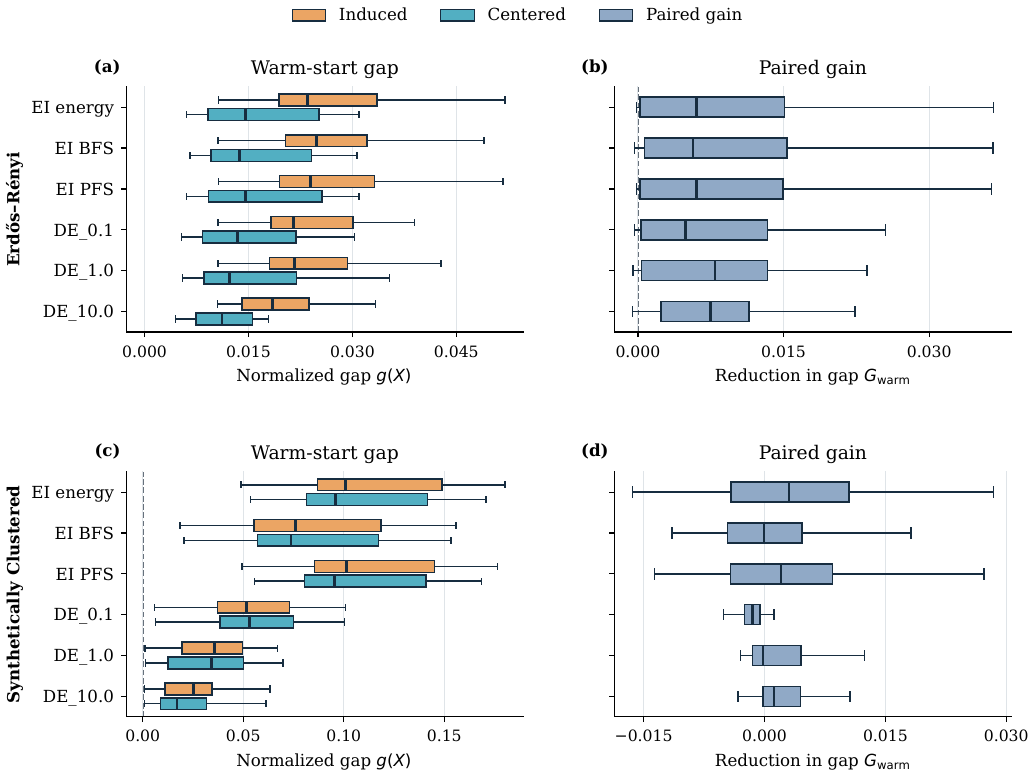}
\caption{Normalized warm-start gaps (a, c) and paired gains from centering (b, d) for ER (top) and Synthetically Clustered (bottom) instances. Lower gaps and higher gains are preferable. Each observation is an instance mean over three trials. In all boxplots, the line marks the median, the box spans the interquartile range and the whiskers extend to the most extreme observations within 1.5 interquartile ranges of the box. Points beyond the whiskers are omitted from the display but contribute to the summaries. Horizontal scales vary across panels.}
\label{fig:qpu-energy}\label{fig:qpu-pairs}
\end{figure*}

\paragraph{Comparison of decomposition methods}
Under both formulations, all three DE configurations achieved lower median normalized gaps than the EI baseline in both benchmark families (Fig.~\ref{fig:qpu-energy}a,c). The magnitude of this advantage depended strongly on the benchmark family.

On SC instances, as the DE timeout increased from $0.1$ to $1$ and $10$~ms, the median induced gap decreased from $0.052$ to $0.036$ and $0.025$, respectively, compared with $0.076$ for EI. The corresponding centered gaps were $0.053$, $0.034$, and $0.017$, compared with $0.074$ for EI. Thus, even with the shortest timeout, DE improved on EI under both formulations. At $10$~ms, the median centered gap was less than one quarter of that obtained with EI.

On ER instances, DE yielded median induced gaps of approximately $0.022$, $0.022$, and $0.019$ at $0.1$, $1$, and $10$~ms, respectively, compared with $0.024$ for EI. The corresponding centered gaps were $0.013$, $0.012$, and $0.011$, compared with $0.014$ for EI. The advantage of DE therefore extended to instances without planted clusters, although the distributions overlapped considerably.

\paragraph{Effect of centering on the original objective}
The tighter bound derived in Section~\ref{sec:theoretical-background} does not guarantee that centering improves the energy of every composed assignment. The paired comparisons in Fig.~\ref{fig:qpu-pairs}b,d reveal substantial differences between the two benchmark families.

On ER instances, the median paired gains for DE were approximately $0.005$, $0.008$, and $0.008$ at $0.1$, $1$, and $10$~ms, respectively. Moreover, the lower quartile remained positive at all three timeouts. Even $\mathrm{DE}_{0.1}$ under the centered formulation achieved a lower median gap than $\mathrm{DE}_{10}$ under the induced formulation, suggesting that accounting for cut interactions through the linear biases had a greater effect on typical warm-start quality than extending the embeddings on this family.

On SC instances, the effect of centering was less pronounced and more dependent on the decomposition strategy. The interquartile range of the paired gain lay below zero for $\mathrm{DE}_{0.1}$ and included zero for $\mathrm{DE}_{1}$ and $\mathrm{DE}_{10}$. Nevertheless, $\mathrm{DE}_{10}$ achieved the lowest median gap under the centered formulation. Furthermore, even $\mathrm{DE}_{0.1}$ under the induced formulation outperformed the best centered EI baseline in terms of median gap. These results indicate that, on SC instances, the choice of decomposition strategy had a greater influence on warm-start quality than the choice of block objective.

\subsection{Decomposition quality and embedding resources}

To relate the observed gaps to the bounds in Section~\ref{sec:theoretical-background}, we separate the absolute coefficient mass of the original QUBO into the share retained within the selected blocks, the share crossing block boundaries and the share internal to the residual block. These quantities are given by
\[
 s=\frac{\sum_{a=1}^{k}T_a}{T},\quad
 w=\frac{W}{T},\quad r=\frac{T_0}{T},\quad s+w+r=1.
\]
For the induced formulation, the normalized structural contribution to the bound is $w+r=1-s$. Centering leaves all three shares unchanged because they are computed from the original coefficients. Its effect arises from the contribution of the cut interactions to the linear biases of the sampled blocks.

\begin{figure*}[htbp]
\centering
\includegraphics[width=\linewidth]{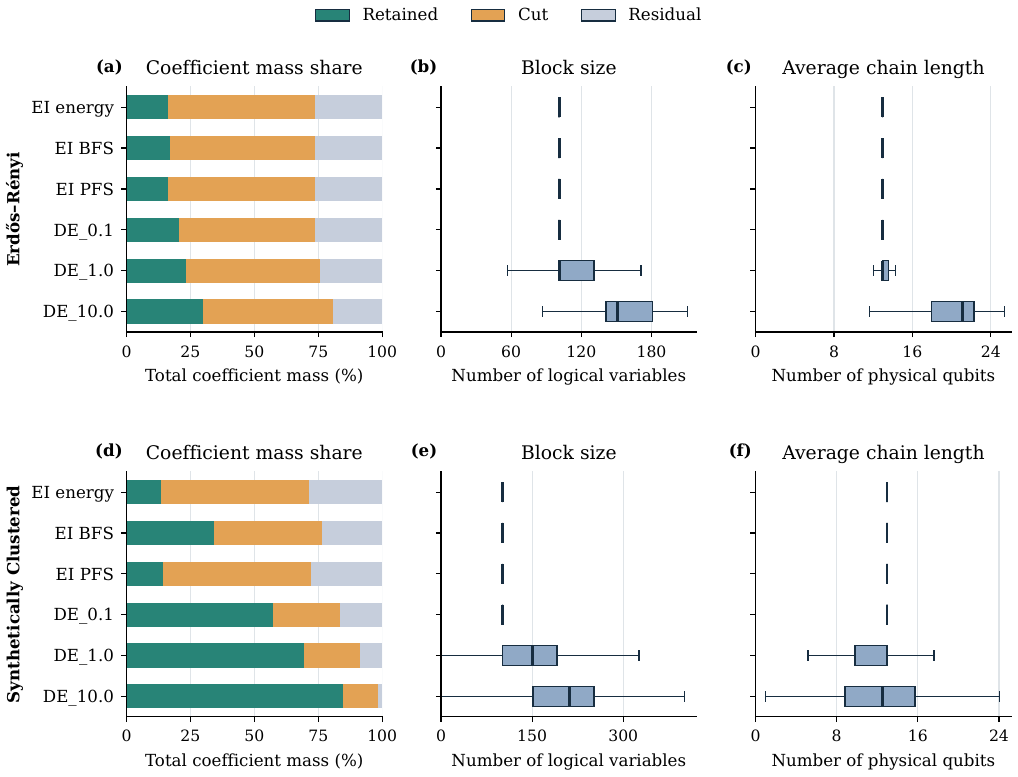}
\caption{Mean shares of the original absolute coefficient mass across instances (a, d), logical variables per block (b, e) and average chain length in physical qubits per logical variable (c, f). Each block embedding is counted once across formulations. Trials yielding more blocks contribute more observations to the embedding distributions. The narrow vertical lines for EI and $\mathrm{DE}_{0.1}$ result from coincident quartiles.}
\label{fig:qpu-embedding}
\end{figure*}

\paragraph{Fraction of the objective retained before sampling}
The ordering observed in the warm-start gaps was also apparent in the partitions before any QPU samples were drawn (Fig.~\ref{fig:qpu-embedding}a,d). On SC instances, DE retained approximately $57\%$, $69\%$, and $85\%$ of the original coefficient mass at $0.1$, $1$, and $10$~ms, respectively, compared with $34\%$ for the best-performing EI variant (EI BFS). Relative to this baseline, $\mathrm{DE}_{10}$ reduced the mean cut share from $42\%$ to $13\%$ and the residual share from $24\%$ to $2\%$.

On ER instances, DE retained approximately $20\%$, $23\%$, and $30\%$ of the original coefficient mass for the three timeout settings, compared with a maximum of $17\%$ among the EI variants. Even at $10$~ms, however, cut interactions accounted for approximately $51\%$ of the original mass and the residual block for a further $19\%$.

These differences have a direct interpretation in terms of the theoretical bounds. Relative to the EI baseline, $\mathrm{DE}_{10}$ reduced the mean structural contribution $1-s$ of the induced bound from approximately $0.66$ to $0.15$ on SC instances and from $0.83$ to $0.70$ on ER instances, consistent with the larger improvement in warm-start quality observed on SC instances. Conversely, for $\mathrm{DE}_{10}$, the reduction in the structural contribution due to centering, \(W_{ss}/(2T)\), amounted to approximately 0.255 on ER instances and only 0.065 on SC instances, consistent with the greater effectiveness of centering on ER instances. The observed energy gaps also depend on the subproblem solver errors, precluding a direct quantitative correspondence with these reductions.

\paragraph{Variable selection at a fixed block size}
The shortest timeout provides an opportunity to examine why DE retained more of the objective. With $0.1$~ms per call, MM failed to extend the initial embeddings. Consequently, $\mathrm{DE}_{0.1}$ and EI used the same block size of 101 variables and essentially identical average chain lengths of 13 physical qubits per variable (Fig.~\ref{fig:qpu-embedding}b,c,e,f). Despite using the same embedding capacity, $\mathrm{DE}_{0.1}$ retained approximately 23 percentage points more mass than the EI baseline on SC instances and three to four percentage points more on ER instances.

A possible explanation for this improvement lies in the different criteria used to prioritize variables. Under the all-zero assignment employed in these experiments, the energy impact of each variable reduces to its linear coefficient, leaving the interaction weights outside the priority calculation for all three EI decomposer strategies. In contrast, the priority criterion employed by DE is independent of any initial assignment and directly incorporates the magnitudes of the coefficients retained within the growing subproblem. Consequently, it reflects the weighted interaction structure of the original instance and is more closely aligned with the objective of maximizing coefficient retention.

Together with the lower median gaps observed under both formulations, these results provide evidence for the effectiveness of the proposed priority queue independently of any increase in block size.

\paragraph{Embedding resources}
At $1$~ms, MM extended a subset of the embeddings, with the median block size remaining close to 101 on ER instances and increasing to approximately 150 on SC instances. At $10$~ms, the median reached approximately 150 variables on ER instances and 210 on SC instances (Fig.~\ref{fig:qpu-embedding}b,e).

To assess the physical cost of these extensions, we consider the average chain length (ACL), defined as the average number of physical qubits per chain in an embedding~\cite{gomez2026addressing}. On ER instances, the median ACL increased from approximately 13 at $0.1$~ms to 21 at $10$~ms (Fig.~\ref{fig:qpu-embedding}c). This behavior is consistent with the relatively homogeneous distribution of interactions in ER graphs, where increasing the block size at a given density typically increases the connectivity requirements of the embedding.

On SC instances, however, the median ACL remained slightly below that of the clique embedding at $10$~ms, despite the median block size more than doubling (Fig.~\ref{fig:qpu-embedding}f). A possible explanation lies in the lower density of interactions outside the planted clusters, which allows additional variables to be incorporated with comparatively modest connectivity requirements. Furthermore, the successive calls to MM provide opportunities to reorganize the existing chains and exploit the sparsity of the resulting subproblems. Consequently, DE accommodated substantially larger blocks while requiring slightly fewer physical qubits per logical variable than the EI baseline.

\subsection{Computational cost of warm-start generation}

A decomposition can accommodate larger subproblems at the expense of additional time spent finding suitable embeddings. To determine where this cost arises, we measured the elapsed time required to construct the embedded subproblems and, separately, the time required to generate a complete warm start from them. Within the latter interval, we also examined the hardware-reported QPU access time for each block.

\begin{figure*}[htbp]
\centering
\includegraphics[width=\linewidth]{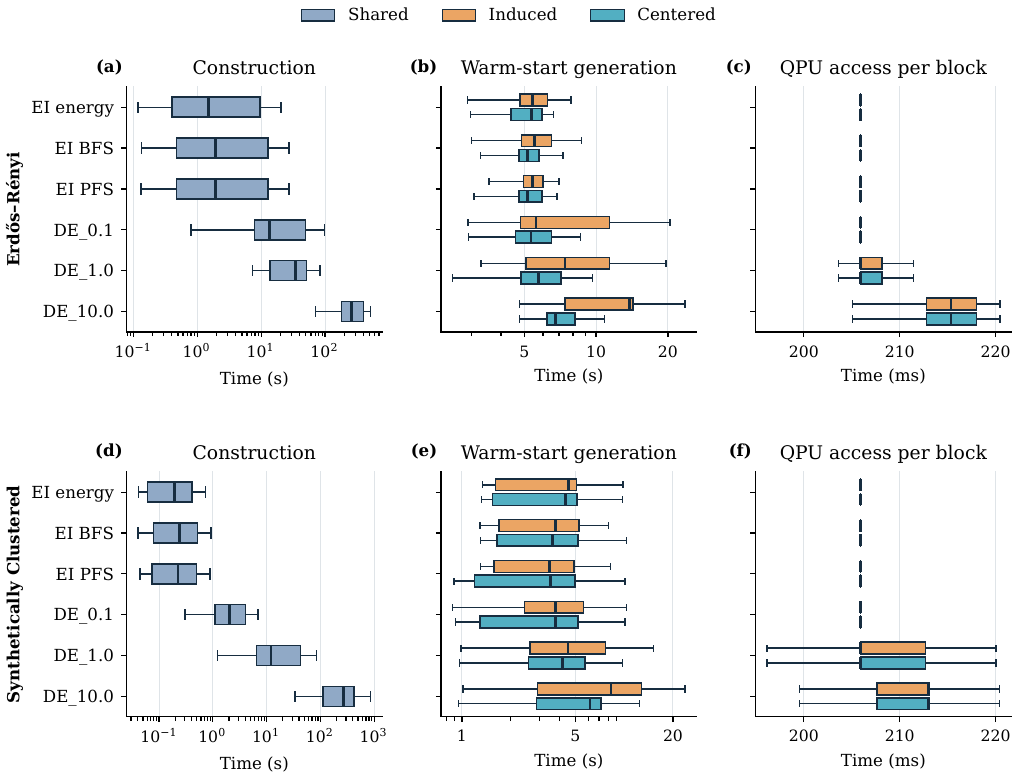}
\caption{Construction time (a, d), elapsed time to generate one warm start across all selected blocks (b, e), and QPU access time per block submission of 1,000 reads (c, f) for ER (top) and SC (bottom) instances. The first two columns show instance means over three trials on logarithmic scales in seconds. Construction is shared across formulations. The last column shows individual block submissions on a common linear scale in milliseconds. QPU access is included in the elapsed time for warm-start generation.}
\label{fig:qpu-construction}\label{fig:qpu-runtime}\label{fig:qpu-access}
\end{figure*}

\paragraph{Construction time}
Construction includes variable selection, embedding, validation, structural measurements and preparation of both block objectives. EI retrieved cached clique embeddings, whereas DE maintained the priority queue and attempted to extend each embedding. Even unsuccessful attempts incurred a cost. Consequently, $\mathrm{DE}_{0.1}$ was the fastest DE configuration but required more construction time than EI (Fig.~\ref{fig:qpu-construction}a,d). On SC instances, median construction times were approximately $2$, $12$, and $270$~s at $0.1$, $1$, and $10$~ms, respectively, compared with $0.2$~s for EI. On ER instances, the corresponding medians were approximately $14$, $34$, and $260$~s, compared with $1.5$~s for EI. The additional time spent on embedding was therefore substantial in both families, despite the marked difference in the resulting energy improvements.

\paragraph{Sampling and composition}
Once the blocks were available, $\mathrm{DE}_{0.1}$ yielded median warm-start generation times comparable to those of EI in both families (Fig.~\ref{fig:qpu-runtime}b,e). For $\mathrm{DE}_{0.1}$, generating a warm start took approximately $3.8$~s on SC instances and $5$--$6$~s on ER instances, compared with approximately $3.5$~s and $5$~s for EI, respectively. The two stages are summarized separately, so their medians cannot be added to obtain the median end-to-end runtime.

For $\mathrm{DE}_{1}$, the median elapsed time on ER instances was approximately $7.4$~s for the induced formulation and $5.8$~s for the centered formulation. On SC instances, the corresponding medians were approximately $4.5$ and $4.2$~s. For $\mathrm{DE}_{10}$, these times increased to approximately $14$ and $7$~s on ER instances and $8$ and $6$~s on SC instances. These measurements include submitting the blocks, waiting for the results, processing the samples and composing the full assignment. Since the induced formulation was evaluated first in each pair, the observed differences cannot be attributed to centering independently of execution order.

QPU access time varied little across configurations (Fig.~\ref{fig:qpu-access}c,f). The median per submission of 1,000 reads was close to $206$~ms for EI and both shorter DE timeouts. For $\mathrm{DE}_{10}$, it increased to approximately $215$~ms on ER instances and $213$~ms on SC instances. Within each configuration, both formulations required nearly identical QPU access times. Most of the additional cost of increasing the timeout therefore arose during classical construction.

\paragraph{Trade-off between construction time and warm-start quality}
The shortest timeout offered the least expensive way to improve on EI within the DE configurations evaluated. On SC instances, allowing $1$~ms per extension attempt increased median construction time by about ten seconds relative to $\mathrm{DE}_{0.1}$, while reducing the median centered gap from $0.053$ to $0.034$. The lowest median gap, $0.017$, required several minutes of construction at $10$~ms. On ER instances, increasing the timeout from $0.1$ to $10$~ms reduced the median centered gap by only about $0.002$. The additional construction time therefore yielded its clearest benefit when DE could retain a substantial fraction of the objective within larger blocks. Since the two families differ in both graph structure and coefficient distributions, the comparison cannot attribute this difference to clustering alone.

The fixed-size comparison suggests a simpler alternative when construction time is limited. One could use the DE priority queue to select the variables of each block, embed them directly using the cached clique embedding and omit MM entirely. In the $\mathrm{DE}_{0.1}$ runs, the unsuccessful extension attempts incurred a computational cost without changing the final block sizes. The improvements over EI in retained mass and warm-start quality were therefore already attainable with clique-sized blocks. A direct evaluation of this variant would establish how much construction time can be saved by omitting MM and whether the same gains persist across a broader range of instances.

\section{Conclusions}\label{sec:conclusions}

In this work, we introduced Decoembedder, a framework for jointly addressing the decomposition and minor-embedding of QUBO instances with the objective of generating high-quality warm starts for problems exceeding the embedding capacity of a quantum annealer. The proposed methodology exploits the connectivity of the target hardware while favoring the retention of a substantial fraction of the original objective within the resulting subproblems.

The theoretical analysis provides upper bounds on the expected optimality gap of the composed warm start, distinguishing the contribution of the subproblem solver errors from that introduced by the decomposition itself. These bounds motivate the construction of large, well-isolated subproblems and lead to a centered formulation that reduces the structural contribution to the error bound without requiring additional embedding resources. Interestingly, this formulation can be obtained directly by transforming the original QUBO into its Ising representation before the decomposition.

An inherent limitation of this and other decomposition-based approaches that independently solve subproblems is that their effectiveness depends on the decomposability of the original instance. As suggested by the theoretical analysis, favorable conditions arise when the instance admits a partition into embeddable subproblems such that the interactions crossing their boundaries account for a relatively small fraction of the total coefficient mass. Conversely, when the distribution of interaction weights is such that any feasible partition necessarily cuts a substantial fraction of this mass, the resulting decomposition penalty may compromise the quality of the composed warm start, even if the individual subproblems are solved to optimality.

The experiments conducted on D-Wave Advantage2 System~1 demonstrate that DE consistently retained a larger fraction of the original coefficient mass and achieved better median warm-start solutions than the Energy Impact variants across both benchmark families. The improvements were particularly pronounced on Synthetically Clustered instances, although they remained observable on Erd\H{o}s--R\'enyi instances, where no cluster structure was imposed. Furthermore, centering generally improved median warm-start quality, although the magnitude and consistency of these improvements depended on the benchmark family and decomposition strategy.

The evaluation of different embedding timeouts revealed a trade-off between computational cost and warm-start quality, with the benefits of additional embedding effort being particularly pronounced on clustered instances. Interestingly, even under the shortest timeout, where Minorminer was unable to extend the initial clique embeddings, DE outperformed the EI variants despite embedding the same number of variables. This finding highlights the contribution of the proposed variable selection criterion independently of the iterative embedding procedure.

Future research will explore the combination of the proposed priority queue with Clique Embedding alone, as well as adaptive strategies that balance the additional coefficient mass retained through embedding extensions against their computational cost. Further theoretical developments include tighter error bounds and candidate-specific bounds on conditional regret to discriminate among subproblem solutions of comparable energy. Moreover, since the proposed framework does not rely on topology-specific properties, its evaluation can be extended to other quantum annealing architectures and broader classes of optimization problems. Finally, further experimentation will be required to determine whether the improvements in warm-start quality compensate for the additional construction cost through faster convergence or better final solutions in subsequent optimization procedures.

\section*{Declaration of Generative AI Use}
The authors acknowledge the use of large language models as supporting tools for language refinement, software development, experimental implementation, literature searches, and cross-checking theoretical concepts. The authors have reviewed and verified the resulting content and take full responsibility for the final manuscript.

\section*{Acknowledgments}
This work was supported by the Basque Government through the BIKAINTEK PhD support program and by the European Union through the Q-VERSE project (HORIZON-CL4-2025-03-DIGITAL-EMERGING-02, grant agreement No.~101293734).

\bibliography{reference}

\appendix
\section{Optimality of the centered allocation}
\label{app:simmetric_cut_optimality}

The centered formulation introduced in
Section~\ref{subsec:energy-guarantees} reduces the contribution
of the cut interactions to the warm-start optimality gap bound
from $W$ to $W/2$. Here, we examine whether an alternative
modification of the linear biases could further reduce this
contribution.

Recall from \eqref{eq:decomposition-identity} that
\[
 F(x)=\sum_{a=0}^k f_a(x_{S_a})+C(x),
 \qquad
 C(x)=\sum_{\{i,j\}\in\mathcal E_{\rm cut}}J_{ij}x_ix_j.
\]
Consider approximating $C$ by an arbitrary affine function
\[
 L(x)=b+\sum_{i=1}^n\alpha_i x_i,
 \qquad \alpha_i,b\in\mathbb R.
\]
Such an approximation can be incorporated into the block
objectives by modifying their linear biases without introducing
additional quadratic interactions. The discarded contribution
is then $H_L(x)=C(x)-L(x)$.

Let $X^L$ denote the concatenated assignment obtained from
the modified block objectives and $\varepsilon_a^L$ an upper
bound on the corresponding expected additive optimality gap
of block $a$. Following the argument of
Proposition~\ref{thm:result-1}, we obtain
\begin{equation}\label{eq:general-affine-bound}
 \mathbb E[F(X^L)-F^\star]
 \le \sum_{a=0}^k\varepsilon_a^L+\Delta(L),
 \qquad
 \Delta(L)=\max_x H_L(x)-\min_x H_L(x),
\end{equation}
where $\Delta(L)$ is the maximum variation of the discarded
contribution between any two assignments.

The following result establishes the optimality of the
centered allocation with respect to this criterion. Its
proof exploits a classical symmetry argument from
multivariate approximation theory
\cite[Theorem~3.2]{xu2005best},
\cite[Proposition~4]{dressler2025optimization}.

\begin{proposition}\label{prop:optimal-affine-centering}
Let $\mathcal A$ denote the space of affine functions on
$\{0,1\}^n$ and let
\[
 L_c(x)=\frac12
 \sum_{\{i,j\}\in\mathcal E_{\rm cut}}J_{ij}(x_i+x_j)
\]
be the approximation associated with the centered allocation.
Then
\[
 \Delta(L_c)=\min_{L\in\mathcal A}\Delta(L)
 \le \frac W2.
\]
\end{proposition}

\begin{proof}
Introduce the centered variables $z_i=x_i-\tfrac12$ and
define
\[
 R(z)=\sum_{\{i,j\}\in\mathcal E_{\rm cut}}J_{ij}z_iz_j.
\]
By \eqref{eq:centered-edge-identity}, $H_{L_c}(x)$ coincides
with $R(z)$ up to an additive constant. For any
$L\in\mathcal A$, the corresponding discarded contribution
can therefore be expressed as
\[
 G(z)=R(z)+a^{\mathsf T}z+b'
\]
for some $a\in\mathbb R^n$ and $b'\in\mathbb R$.

Since $R(-z)=R(z)$ and the domain
$\{-\tfrac12,\tfrac12\}^n$ is symmetric under
$z\mapsto -z$, we have
\[
 \min_z G(z)
 \le \frac{G(z)+G(-z)}{2}
 =R(z)+b'
 \le\max_z G(z).
\]
Taking the minimum and maximum of $R$ yields
\[
 \Delta(L_c)
 =\max_z R(z)-\min_z R(z)
 \le\max_z G(z)-\min_z G(z)
 =\Delta(L).
\]
Finally, each product $z_iz_j$ takes values in
$\{-1/4,1/4\}$, giving $\Delta(L_c)\le W/2$.
\end{proof}

Consequently, the bound in Proposition~\ref{thm:result-4}
can be refined as
\[
 \mathbb E[F(\widetilde X)-F^\star]
 \le \sum_{a=0}^k\widetilde\varepsilon_a+\Delta(L_c)
 \le \sum_{a=0}^k\widetilde\varepsilon_a+\frac W2.
\]
The first bound can be strictly tighter because interactions
sharing variables may be unable to attain their maximum
variations simultaneously. However, evaluating $\Delta(L_c)$
requires determining the extrema of a quadratic binary
function, whereas $W/2$ can be computed directly from the
cut coefficients.

Finally, the optimality established above concerns the
contribution of the cut approximation to
\eqref{eq:general-affine-bound}. Modifying the linear biases
may also affect the block solver errors, so the centered
allocation does not necessarily minimize the resulting
warm-start energy.
\section{Assignment stability in Hamming distance}
\label{subsec:hamming-stability}

Similar objective values do not necessarily imply similar
assignments. To relate the energy bounds derived in
Section~\ref{subsec:conditional-stability} to assignment
stability, we consider the growth of the subproblem objective
with Hamming distance from its minimizer.

Let $q_S$ denote the subproblem objective associated with
block $S$, and let $b_S$ bound the variation of the remaining
boundary contribution for any fixed exterior assignment.
Accordingly, $(q_S,b_S)=(f_S,B_S)$ for the induced formulation
and $(q_S,b_S)=(\widetilde f_S,B_S/2)$ for the centered
formulation.

\begin{proposition}\label{thm:result-11}
Suppose that $q_S$ has a unique minimizer $u^\star$ and that,
for some $\mu_S>0$,
\[
 q_S(v)-q_S(u^\star)\geq \mu_S d_H(v,u^\star)
 \quad\text{for all }v,
\]
where $d_H$ denotes the Hamming distance. Let $U$ be a random
block assignment satisfying
$\mathbb E[q_S(U)-q_S(u^\star)]\leq\epsilon_S$.
Then, for any exterior assignment $y$ and any conditional
minimizer $v_y\in\arg\min_v F(v,y)$,
\[
 \mathbb E[d_H(U,v_y)]
 \leq \frac{\epsilon_S+b_S}{\mu_S}.
\]
\end{proposition}

\begin{proof}
For fixed $y$, write $F(v,y)=q_S(v)+t_y(v)+c(y)$, where
$c(y)$ is independent of $v$. As established in the proof
of Proposition~\ref{thm:result-5}, the range of $t_y$ is at
most $b_S$. Conditional optimality therefore implies
\[
 q_S(v_y)-q_S(u^\star)
 \leq t_y(u^\star)-t_y(v_y)\leq b_S.
\]
Applying the triangle inequality and the growth condition
yields
\[
 d_H(U,v_y)
 \leq d_H(U,u^\star)+d_H(u^\star,v_y)
 \leq \frac{q_S(U)-q_S(u^\star)+b_S}{\mu_S}.
\]
Taking expectations completes the proof.
\end{proof}

Since the binary domain is finite, uniqueness guarantees a
positive growth coefficient, whose largest admissible value is
\[
 \mu_S=\min_{v\neq u^\star}
 \frac{q_S(v)-q_S(u^\star)}{d_H(v,u^\star)}.
\]
In particular, if $b_S<\mu_S$, restoring the boundary
interactions preserves the isolated minimizer for every
exterior assignment. Although centering halves the boundary
term, it may also affect $\mu_S$ and $\epsilon_S$.

For a fixed decomposition, let
$I=\bigcup_{a=1}^k S_a\neq\varnothing$ denote the set of
selected variables. Define the normalized Hamming distance
between two assignments $X$ and $z$ over $I$ as
\begin{equation}\label{eq:selected-hamming}
 D_I(X,z)=\frac{d_H(X_I,z_I)}{|I|}
 =\frac{1}{|I|}\sum_{a=1}^{k}d_H(X_{S_a},z_{S_a}).
\end{equation}
Since the restriction of any global minimizer $x^\star$ to
each block is conditionally optimal given its exterior
assignment, summing Proposition~\ref{thm:result-11} over all
selected blocks under its hypotheses gives
\begin{equation}\label{eq:selected-hamming-optimum}
 \mathbb E[D_I(X,x^\star)]
 \leq \frac{1}{|I|}\sum_{a=1}^k
 \frac{\epsilon_{S_a}+b_{S_a}}{\mu_{S_a}}.
\end{equation}
The expectation is conditional on the decomposition and
requires no independence between block assignments.

To complement the energy-based evaluation in Section~\ref{sec:results}, we measured the normalized Hamming distance between each composed warm start $X$ and the same independently obtained reference assignment $x^{\mathrm{ref}}$ used in Fig.~\ref{fig:qpu-energy}. The comparison considers all logical variables, including residual variables, which were initialized to zero. Both formulations share the same selected and residual variables within each method and trial, although these may differ across methods.

\begin{figure*}[htbp]
\centering
\includegraphics[width=\linewidth]{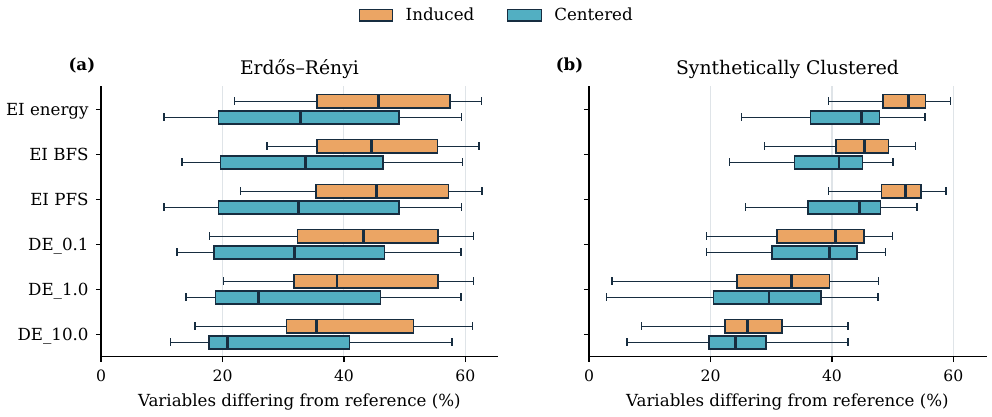}
\caption{Normalized Hamming distance between the composed warm starts and the independent reference assignments on (a) Erd\H{o}s--R\'enyi and (b) Synthetically Clustered instances, expressed as the percentage of variables with differing assignments. Each observation corresponds to the mean over three trials of one instance. Boxes represent the interquartile range, central lines indicate medians, and whiskers extend to the most extreme observations within $1.5$ interquartile ranges of the box. Outliers are omitted.}
\label{fig:qpu-reference-hamming}
\end{figure*}

Figure~\ref{fig:qpu-reference-hamming} shows that DE achieved progressively lower median distances as the MM timeout increased, under both formulations and across both benchmark families. On ER instances, the median distances under the induced formulation were approximately $43\%$, $39\%$, and $36\%$ at $0.1$, $1$, and $10$~ms, respectively, compared with $45\%$ for the best-performing EI variant. The corresponding centered distances were $32\%$, $26\%$, and $21\%$, compared with $33\%$ for EI.

On SC instances, DE achieved median distances of approximately $41\%$, $33\%$, and $26\%$ under the induced formulation and $40\%$, $30\%$, and $24\%$ under the centered formulation, compared with $45\%$ and $41\%$, respectively, for the best-performing EI variant. The advantage of DE over EI was therefore particularly pronounced on this instance family, with $\mathrm{DE}_{10}$ reducing median disagreement by approximately 19 and 17 percentage points under the induced and centered formulations, respectively.

Interestingly, centering consistently reduced median disagreement across all configurations and both benchmark families, although its effect was considerably more pronounced on ER instances. This observation is consistent with the greater influence of cut interactions on this family, as discussed in Section~\ref{sec:results}.

Overall, the improvements in warm-start energy were generally accompanied by greater agreement with the independent reference assignments. However, the global optimality of these assignments is unknown, and distinct assignments may attain similar objective values. Moreover, Eq.~\eqref{eq:selected-hamming-optimum} concerns only selected variables, whereas the empirical comparison considers the complete assignment. The results therefore provide complementary empirical evidence of assignment agreement without constituting a numerical validation of Eq.~\eqref{eq:selected-hamming-optimum}.
\end{document}